# Modernizing a Legacy University Course Platform: A Policy-Driven Self-Hosted Architecture

**Yi-Hsun Chou** **Jui-Pin (Kyle) Chu**

**Abstract—**University course-selection platforms combine bursty enrollment traffic, strict institutional requirements, and strong dependencies on legacy academic systems. This experience report describes the modernization of the National Taiwan University course platform from a student-developed interface into a production, self-hosted university information service. The deployed architecture combined Proxmox-based virtualization, Kubernetes orchestration, Kong-based ingress and load balancing, PostgreSQL, an Elasticsearch-based course-discovery service with Redis caching, a server-side rendered Next.js frontend, centralized university single sign-on, and a RESTful compatibility layer over a session-oriented legacy application. The principal contribution is a policy-driven integration boundary rather than the use of any individual infrastructure technology. The architecture incorporated internal request identity, role-based authorization, infrastructure-level traffic admission, dependency-aware health monitoring, response-time indication, request correlation, and a short-lived transition-token flow for institutional authentication. The primary subject of this report is that design and the operational reasoning behind it, not a performance benchmark; a supporting load evaluation with Grafana k6 using 2,000 virtual users (VUs) is included only to characterize the deployed system’s operational behavior. In the evaluated environment the platform delivered approximately 2,000 HTTP requests per second, with the reported response-time metric below 100 ms and the request error rate below 1%, while Kubernetes autoscaling permitted up to 20 application replicas. Replacing Round-Robin routing with Least Connections reduced the observed imbalance in per-pod database connection utilization. The experience shows how infrastructure policy, workload distribution, observability, and mediated legacy integration can be combined to modernize a mission-critical institutional system under fully self-hosted constraints.

**Practitioner Points**

- Move peak-period admission control before the application tier so that lower-priority or ineligible requests do not consume application and database capacity before policy is evaluated.
- Monitor the dependency path, not only the container: a connector pod may be healthy while the legacy resource is unavailable or slow.
- Treat load balancing, autoscaling, and database connection pooling as one capacity problem; equal pool limits do not guarantee equal utilization when request duration varies.

## 1 Introduction

### 1.1 Institutional context and motivation

Course-information and course-selection systems are persistent points of interaction between a university and its students. They are used repeatedly for course discovery, enrollment planning, restriction checking, timetable construction, and registration-related operations. At National Taiwan University (NTU), the previous course interface used a workflow similar to an electronic shopping cart, while several operations opened additional browser windows and interrupted the user’s task flow. Because the system was revisited throughout every enrollment cycle, these interaction costs attracted sustained student attention.

NTUCourse Neo began as a student-developed interface created in an academic project. The prototype reorganized course information and modernized the course-browsing experience. Following positive student response, the project entered collaboration with the university’s Office of Academic Affairs and was integrated into the institutional course-information environment. The current service is publicly available at https://course.ntu.edu.tw, is identified by NTU as its newest course-information system, and has a public changelog documenting continuing releases through 2026 [1]–[3].

The transition from a classroom prototype to an institutional service is an instance of digital transformation within a university setting: an existing institutional workflow was carried onto a modern, production-grade platform without discarding the legacy systems it still depended on. This transition also changed the engineering problem. NTU reports more than 30,000 enrolled students and operates course-information services at university scale [4]. The platform therefore had to remain responsive during short periods of concentrated demand, integrate with established academic workflows, and coexist with systems that predated modern RESTful service design.

## 1.2 Engineering problem and scope

Three constraints shaped the architecture. First, all services had to remain self-hosted within university infrastructure. Managed relational databases, managed Kubernetes services, and other Platform-as-a-Service offerings were excluded. Database availability, cluster operation, network configuration, ingress, backups, monitoring, upgrades, and recovery therefore became responsibilities of the project and institutional operations teams.

Second, the modern application could not replace every institutional dependency at once. The existing course system was a session-oriented web application without a stable RESTful interface. The new platform required incremental integration without direct writes to protected legacy tables and without duplicating business rules that were still authoritative in the existing application. Incremental coexistence is a recurring concern in legacy-to-service migrations, where a complete replacement can create disproportionate operational risk [5], [6].

Third, peak enrollment traffic required differentiated treatment. Not every request had the same institutional role, network trust level, or enrollment priority. If all admission and authorization decisions were implemented inside the application, every request would consume application CPU, memory, and potentially database connections before the policy decision was made. The architecture therefore moved selected controls to the infrastructure boundary.

This article reports the resulting system as a completed software-system project and operational experience report. Its primary subject is the system design itself, the policy-driven gateway and legacy-integration architecture described in the sections that follow, rather than a performance study. It does not claim a novel scheduling algorithm, a new formal authorization model, or a generalized benchmark of Kubernetes, and the load-test figures reported later in the article are included as supporting operational evidence for the design rather than as a controlled benchmark study in their own right. Instead, the article focuses on how established techniques were combined to address the practical constraints of a production university information system.

## 1.3 Related practice

Legacy modernization frequently increases architectural complexity before it reduces it. Empirical work on migration from monoliths to microservices has shown that modernization can temporarily increase technical debt even when maintainability later improves [5]. Case studies using incremental migration patterns similarly emphasize coexistence between new services and unmigrated modules rather than an immediate “big bang” replacement [6].

Microservice practitioners commonly report the use of API gateways, resource monitoring, load balancing, and end-to-end testing as recurring design and operational concerns [7]. API-gateway patterns provide a fixed entry point through which routing and cross-cutting policies can be centralized, although the gateway itself becomes an important operational component [8]. The architecture reported here follows this general direction but places particular emphasis on policy enforcement before application processing and on the health and behavior of a legacy dependency behind the gateway.

Kubernetes provided the orchestration substrate. Its design lineage emphasizes declarative management and large-scale container scheduling, while production mechanisms such as Deployments, health probes, Services, and Horizontal Pod Autoscaling provide the operational primitives required by replicated web services [9], [10].

## 1.4 Contributions

The practical contributions of this work are as follows:

1. a self-hosted production architecture for a university-wide course-information platform;

2. a read-optimized course-search architecture that synchronized authoritative course records from the legacy system into PostgreSQL, indexed searchable fields in Elasticsearch, and cached repeated search results in Redis;

3. a RESTful compatibility layer that enables incremental use of a session-oriented legacy system without direct application access to legacy database tables;

4. an internal request-identity and trust-validation mechanism that supplements IP allowlisting with service identity, authorization context, and request characteristics;

5. infrastructure-level, privilege-based traffic admission for high-demand enrollment periods;

6. dependency-aware health monitoring, response-time indication, and request correlation for the legacy connector; and

7. practical observations about Kubernetes autoscaling, database connection-pool allocation, and Round-Robin versus Least Connections routing.

The Grafana k6 load evaluation reported in Section 4 (2,000 VUs) supports the above design contributions with operational evidence; it is not itself a controlled benchmark study or a separate contribution of this article.

# 2 Requirements and System Architecture

## 2.1 Self-hosted deployment requirement

The primary institutional requirement was that the complete platform operate inside the university’s own data center. The stated goal was to retain direct institutional control over student-related information and reduce dependence on external service providers. The important architectural consequence was not an intrinsic claim that self-hosting is more secure, but a transfer of responsibility: functions often delegated to cloud providers became local engineering concerns.

The university already maintained a data-center environment, which reduced the need to establish a new physical hosting facility. New machines were integrated into the existing infrastructure, and the architecture had to preserve isolation among infrastructure roles while allowing the application tier to scale independently from database and legacy resources.

## 2.2 Virtualization layer

Proxmox Virtual Environment (PVE) formed the hypervisor layer. Rather than installing all components directly on physical servers, multiple virtual machines were provisioned for Kubernetes control-plane nodes, worker nodes, database services, and supporting infrastructure. PVE provides integrated virtual-machine lifecycle and resource management [11].

Virtualization simplified remote restart and recovery, reduced coupling between application deployment and physical hardware, and allowed infrastructure roles to be isolated. For technical precision, this article describes the deployment as *self-hosted Kubernetes on virtualized on-premises infrastructure*; the Kubernetes worker nodes were virtual machines rather than Kubernetes processes running directly on bare-metal hosts.

## 2.3 Application and data layers

The application layer contained two principal services: a Next.js frontend and a Node.js-based API tier. Selected frontend pages required server-side rendering (SSR), so the frontend could not be delivered exclusively from a static file server. The API tier exposed the modern application contract and mediated access to institutional functions. RESTful interfaces were documented using an OpenAPI-compatible description model [12].

PostgreSQL provided persistent application storage on resource-rich virtual machines. The legacy course system remained a separate institutional dependency. The modern platform did not treat the legacy database as a shared internal datastore; access was mediated through a controlled connector and API boundary.

The course-search backend used PostgreSQL, Elasticsearch, and Redis. A scheduled ingestion process synchronized authoritative course records from the legacy system into PostgreSQL, after which searchable fields were indexed in Elasticsearch. Elasticsearch applied Chinese-language text analysis to searchable text fields, while structured fields supported exact-match filtering. The search API exposed these capabilities through multiple search modes. Redis cached search results on demand, while a scheduled cache-warming process proactively refreshed a predefined set of common query results to reduce cold-cache misses during periods of concentrated demand.

Figure 1 summarizes the resulting architecture.

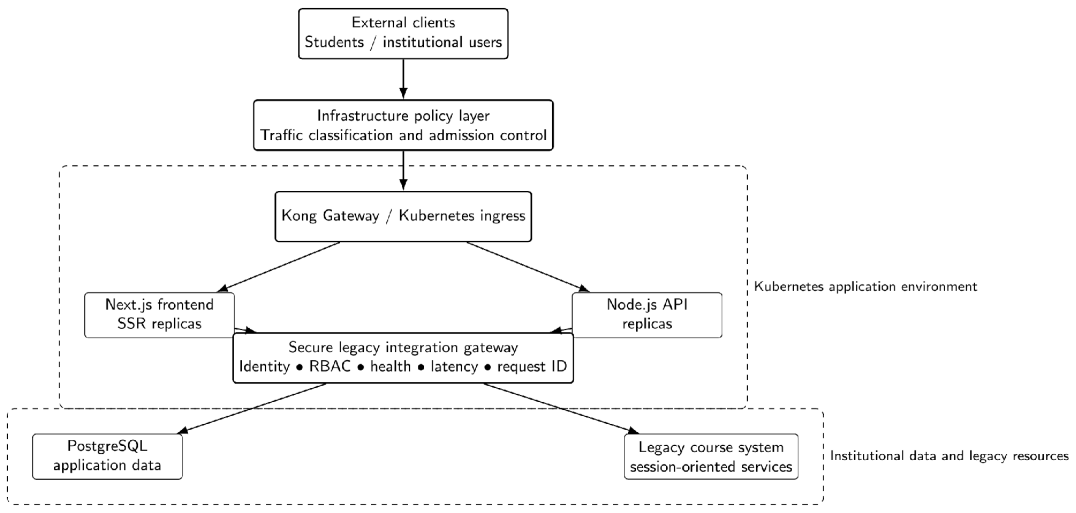

**Fig. 1. Overall architecture of the self-hosted course platform. The policy layer classifies traffic before application processing, while the secure integration gateway mediates access to institutional data and legacy functions.**

## 2.4 Rationale for Kubernetes

Kubernetes was selected primarily to support horizontal replication. Node.js efficiently handles asynchronous I/O, but a single application process does not automatically distribute its execution across all available CPU cores. Multiple replicas therefore provided a direct mechanism for exploiting available hardware while isolating individual process failures.

Alternative deployment strategies were considered. PM2 clustering would have reduced initial orchestration complexity, but process supervision, dependency management, and deployment conventions would have remained closely coupled to each host operating system. Virtual-machine-based scaling would have provided stronger isolation per replica but would have consumed more resources and provisioned more slowly. Kubernetes provided declarative Deployments, service discovery, rolling updates, health management, ingress integration, and Horizontal Pod Autoscaling (HPA) within one operational model [9], [10].

The development team also had prior Docker and Kubernetes experience. This organizational capability was relevant to the decision: Kubernetes would have imposed a substantially larger operational burden on a team without container-orchestration experience.

## 2.5 Cluster deployment and networking

The cluster was bootstrapped using `kubeadm`, with a control-plane node and multiple worker nodes hosted as Proxmox virtual machines [13]. Unlike a managed Kubernetes service, the deployment required local configuration of networking, external addressing, node joining, and recovery procedures.

Flannel was used for cluster networking. During setup, worker nodes occasionally joined the cluster successfully but subsequently produced connection-refused errors for service or pod communication. Diagnosing these failures required examination of routes, daemon state, firewall behavior, and cluster configuration. The experience reinforced a practical distinction between successful node registration and a fully functional data plane.

External service exposure also differed from a cloud deployment. NodePort was available but provided a comparatively low-level interface. MetalLB was therefore used to provide load-balancer addresses for the on-premises cluster [14].

## 2.6 Ingress-controller evaluation

Kubernetes Ingress describes HTTP and HTTPS routing but requires an ingress controller to implement routing and policy behavior [15]. Kong, Istio with Envoy, Traefik, and NGINX Ingress Controller were evaluated.

Istio provided extensive service-mesh functionality and a programmable Envoy-based data plane. In project stress tests, however, the sidecar model increased aggregate CPU and memory consumption as replica count grew. The additional functionality exceeded the project’s immediate requirements and reduced resources available to application workloads.

Kong Ingress Controller was selected because its Kubernetes deployment was comparatively direct and it supplied the required routing, gateway, and upstream load-balancing capabilities without requiring an Envoy sidecar beside every application pod [16]. Kong also provided both Round-Robin and Least Connections upstream algorithms, which became important during database connection-pool tuning [17].

## 2.7 Frontend optimization

The frontend originated from the NTUCourse Neo prototype and used Next.js. Because the original development period was short, several components were initially loaded eagerly. These components were later refactored to use dynamic imports and lazy loading, reducing the JavaScript required during initial rendering. Next.js provides dynamic imports specifically for deferring client components or libraries until required [18].

A custom least-recently-used cache was introduced to reduce repeated server-side rendering for selected responses. The cache reduced repeated work but did not eliminate the dominant bottleneck observed during stress testing: one replica could become saturated while other replicas retained capacity. This observation later reinforced the importance of request distribution over purely local optimization.

Gzip compression was disabled in the frontend service because an external gateway already compressed responses. Centralizing compression avoided duplicate CPU work while preserving compressed content for clients.

# 3 Policy-Driven Gateway and Secure Legacy Integration

## 3.1 Legacy compatibility layer

The legacy course application used a traditional session-oriented web architecture and did not expose stable RESTful endpoints. Direct writes to the legacy database were proposed as an expedient integration method. This approach was rejected because it would bypass application validation, couple the new platform to internal table structures, and create a high-risk path before mature authorization boundaries were established.

Instead, a set of PHP APIs was implemented over existing legacy functions. The wrapper retained established business logic and session behavior while exposing controlled operations to the modern platform. This approach resembles incremental modernization strategies in which a mediated boundary allows new and legacy components to coexist while migration proceeds [6].

The connector was deliberately designed as more than a transparent reverse proxy. It provided a policy-enforcement boundary at which identity, authorization, admission control, dependency health, and observability could be applied consistently.

## 3.2 Internal request identity and trust validation

IP allowlisting was useful but insufficient as the sole trust mechanism. A request originating from an approved network address did not, by itself, establish the identity, authorization context, or expected behavior of the caller. Container workloads may be rescheduled, infrastructure paths may be shared, and a compromised component inside an allowed range may still issue unauthorized requests.

An internal request-identity mechanism was therefore introduced between the modern platform and the legacy integration layer. Each forwarded request carried an internally verifiable identity associated with the calling service and its authorization context. Validation considered multiple attributes, including network origin, service or deployment identity, assigned application role, expected request characteristics, and observed request behavior.

This mechanism supplemented network-level restrictions rather than replacing them. The design is consistent with the broader zero-trust principle that network location alone should not determine resource trust, but this work does not claim implementation of a complete zero-trust architecture [19].

For security reasons, this article intentionally omits the internal key format, signing or verification details, secret location, rotation procedure, and bypass conditions.

## 3.3 Role-based access control

Authentication identified a user or service, but privileged legacy operations also required authorization. The gateway therefore applied a role-based access-control (RBAC) strategy. RBAC associates permissions with organizational roles and assigns users or services to the roles required by their responsibilities [20], [21].

Protected RESTful operations were mapped to approved roles, and authorization was evaluated before the request reached the legacy system. The design separated three concerns: identity, authentication, and authorization. This reduced the set of legacy operations available to any single caller and limited dependence on legacy authorization logic originally designed for interactive browser sessions.

## 3.4 Infrastructure-level privilege-based traffic control

During peak enrollment periods, performing all traffic classification inside the application would consume application resources before a request could be rejected, delayed, or deprioritized. The architecture therefore moved privilege-based traffic admission to the infrastructure layer.

Four classes were used in the operational policy:

1. pre-enrollment course traffic;
2. inter-university course pre-enrollment traffic;
3. requests originating outside the NTU network range `140.112.0.0/16`; and
4. high-privilege NTU users or services, excluding the inter-university system.

The categories reflected different institutional workflows and trust levels. During high-traffic periods, the gateway applied differentiated admission and forwarding policies according to enrollment workflow, network origin, and caller privilege before requests reached the application tier. The implementation details of the precedence rules are omitted because they are operationally sensitive and because the exact policy can change between enrollment periods.

Offloading this function to the infrastructure layer produced four practical benefits: lower-priority traffic did not unnecessarily consume application execution time, database pools were protected from avoidable demand, critical institutional workflows retained capacity during contention, and policy could be adjusted without modifying business logic.

Figure 2 shows the processing boundary.

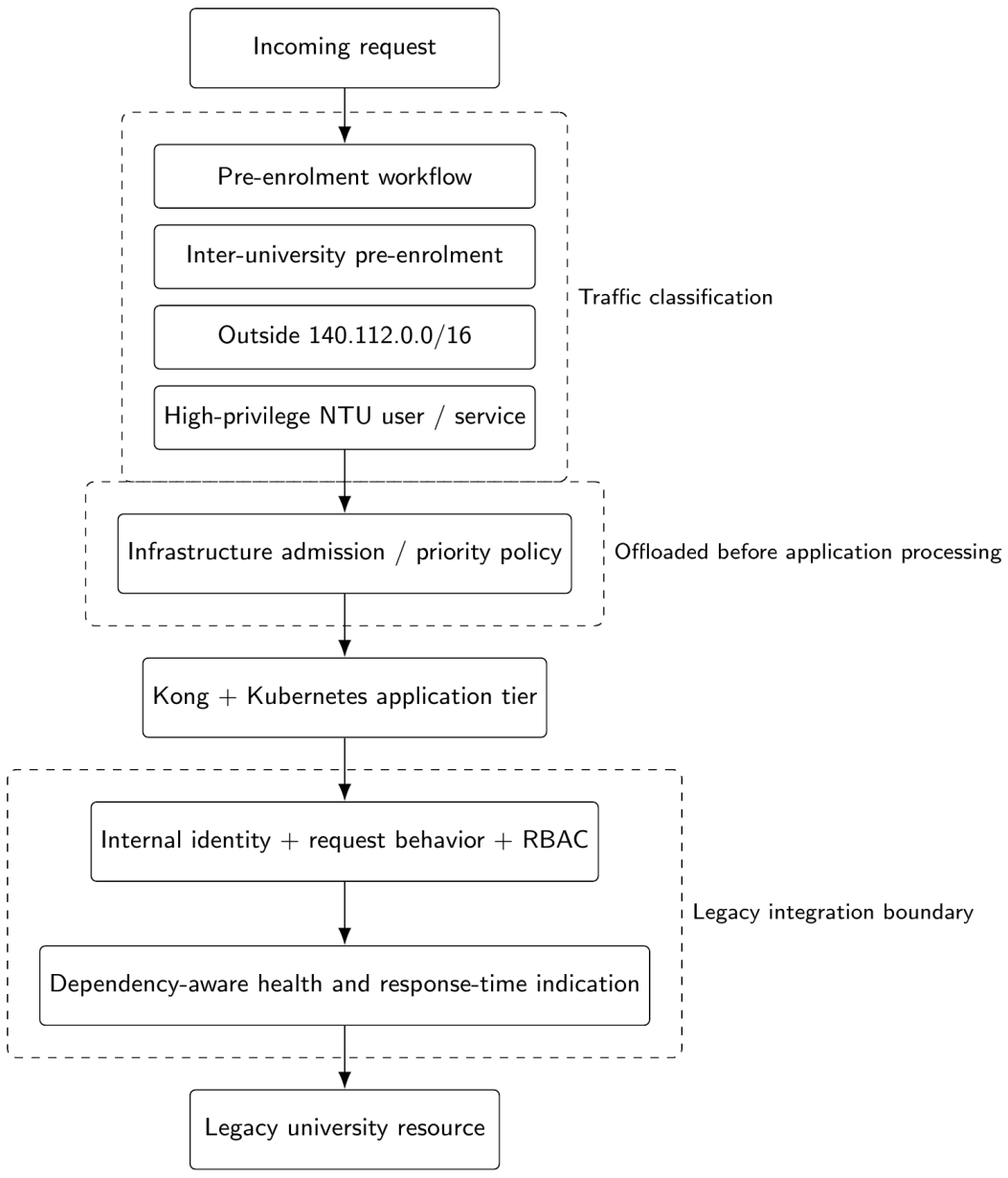

**Fig. 2. Policy-driven request admission and secure legacy integration. Traffic classification and privilege policy are applied before requests reach application services; identity, authorization, dependency health, and latency reporting are applied at the legacy integration boundary.**

## 3.5 University SSO and transition-token exchange

Integration with the university’s centralized single sign-on (SSO) service was mandatory for an institutional application. The integration process was complicated by limited protocol documentation, multiple encrypted and unencrypted methods, and callback variations. Required identity-provider attributes differed between methods, and failed attempts did not always produce actionable error messages. Coordination with the university network center was therefore necessary to identify a compatible flow.

The institutional callback, part of the university’s NTU SSO 2.0 integration, was implemented as an HTML page with hidden fields and JavaScript-based form submission. Returning the final application bearer token directly through a URL was considered undesirable because bearer credentials can be exposed through browser history, logs, referrer data, or intermediary systems. Contemporary OAuth security guidance emphasizes protection of browser-based redirect flows and bearer credentials [22].

A short-lived transition-token mechanism was therefore introduced. After successful institutional authentication, the callback delivered a temporary, single-purpose credential placed in the URL fragment, the portion of the URL following the # character, rather than in the query string or path. The fragment is dereferenced solely by the user agent and is excluded by construction from the request-target that a browser sends to a server [23], [24], and it is readable only by script running in the browser, through the document’s URL object [25]. Placing the credential there therefore avoids the ordinary request-line logging that a query-string or path-embedded token would receive at the origin server and at any firewall, reverse proxy, or gateway sitting in the request path, regardless of TLS termination point.

This protection is specific to the network path and does not extend to the browser itself. Fragment-bearing URLs can persist in browser history, and current OAuth security guidance identifies this as a known retention risk for credentials delivered through the fragment [22]. The same guidance also documents cases in which a user agent reattaches an original fragment to the target of a subsequent redirect, which can expose the fragment to an unintended destination unless the callback’s permitted redirect targets are tightly restricted [22]. Fragment placement by itself does not defend against this class of risk; in the deployed system, the callback restricted redirect targets to the registered application origin, closing the open-redirector path through which fragment reattachment would otherwise leak the credential.

The technique of returning a credential through the URI fragment was popularized by OAuth 2.0’s implicit grant, invoked here as historical precedent for the mechanism rather than as a safety endorsement [26]. Current OAuth security guidance recommends against the implicit grant precisely because it returns the access token directly in the authorization response, where a fragment-exposed bearer credential is immediately replayable by whoever obtains it [22]. The design reported here differs in one respect that matters: the fragment carried only a narrow, single-purpose exchange credential rather than the long-lived access token itself, and the frontend forwarded it to the application backend for validation and exchange rather than using it directly. This makes the design safer than direct implicit-style token delivery only to the extent that the exchange step enforces single use, short validity, and binding to the intended caller; fragment placement alone does not provide that guarantee.

The transition credential was additionally constrained to a 5-second validity window, narrowing the interval in which a copy retained in browser history or exposed through an unanticipated channel could be replayed. The frontend read the token from the fragment and forwarded it to the application backend, which validated it and exchanged it for the actual application session or access token. The long-lived application credential was therefore not directly returned through the institutional callback channel.

The transition token was valid for exactly one purpose, exchange for an access token. Every step prior to a successful exchange, including the institutional callback itself and the token’s brief transit through the browser, was accordingly treated as non-trusted, and no application privilege was granted until the exchange completed.

Figure 3 summarizes the flow. The figure is intentionally architectural and omits security-sensitive token fields and validation rules.

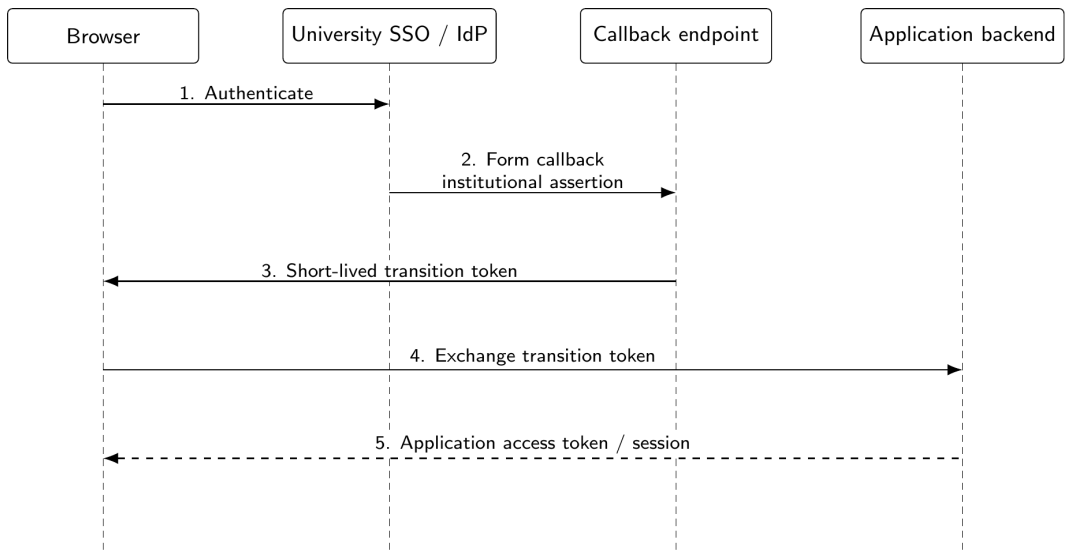

**Fig. 3. Transition-token authentication flow. A short-lived token bridges the institutional (NTU SSO) callback and the application backend, reducing exposure of the final application credential in the browser callback path.**

## 3.6 Dependency-aware health monitoring

A running connector process does not necessarily imply a functioning connector. The connector can remain alive while the legacy resource is unreachable, unresponsive, or returning invalid results. Process-only liveness therefore provided an incomplete service-health signal.

The integration layer included dependency-aware health monitoring that checked the ability to reach required legacy resources and obtain an expected response within an acceptable time. Kubernetes itself distinguishes liveness from readiness and cautions that incorrectly configured liveness probes can cause cascading failures; readiness is commonly used to determine whether a pod should receive traffic when required dependencies are unavailable [27]. For this reason, the architecture is described here as *dependency-aware health monitoring* rather than assuming that every dependency failure should restart the connector process.

The operational goal was to determine whether the complete path to the legacy institutional resource was usable, not merely whether the connector container was running.

## 3.7 Response-time reporting and service indication

The connector also measured the response time of legacy calls and exposed the result as an operational indicator. CPU utilization, pod status, and memory pressure reveal the state of the modern infrastructure but do not directly indicate whether a legacy dependency is slow.

Application-level response-time reporting allowed operators to distinguish among connector failure, network-path failure, legacy-service unavailability, successful but degraded legacy responses, and high-load saturation. The health model was therefore not purely binary: a dependency could remain technically available while operating abnormally slowly. This indication was particularly useful during enrollment peaks because increasing downstream response times could precede user-visible timeouts or localized connection-pool exhaustion.

## 3.8 Request correlation

An `X-Request-ID` was attached to inbound transactions and propagated through gateway, frontend, API, connector, and downstream logs. The identifier reduced troubleshooting time because an individual request could be followed through multiple independently deployed components without relying solely on timestamps or user descriptions.

The implementation used a project-specific identifier. A future implementation could adopt W3C Trace Context, which standardizes HTTP headers for propagating distributed trace identity across services [28]. This article does not claim W3C Trace Context compliance for the deployed version.

# 4 Performance Engineering and Evaluation

This section reports operational evidence for the design decisions described in the preceding sections; it is not a controlled benchmark study, and the load-test figures should be read as characterizing one deployment’s behavior rather than as a general performance claim.

## 4.1 Database connection-pool allocation

Database connectivity became one of the primary scalability constraints during testing. Each application replica maintained an independent database connection pool, so the aggregate connection budget had to be divided among the maximum number of simultaneously deployed database-using replicas.

A straightforward upper-bound allocation is

$$C_{pod} = \frac{C_{app}}{N_{max}},$$

where $C_{pod}$ denotes the nominal connection-pool limit per application pod, $C_{app}$ denotes the connection budget available to application workloads, and $N_{max}$ denotes the maximum number of simultaneously deployed application replicas.

Using the project’s nominal 1,000-connection budget and an evaluated maximum of 20 database-using application replicas gives

$$C_{pod} = \frac{1000}{20} = 50.$$

This expression is a configuration heuristic rather than a complete capacity model. Because configured pool sizes must be integers, the practical per-pod limit is the floor of the ratio when it is not integral; with the values used here the ratio is exact. Administrative access, monitoring, maintenance, backup processes, and other database clients require reserve capacity. More importantly, the expression assumes an even distribution of active work, which did not hold in the observed stress tests.

Figure 4 summarizes the nominal per-pod allocation for a fixed 1,000-connection budget and 20 replicas. The values are model-derived, not measured production data.

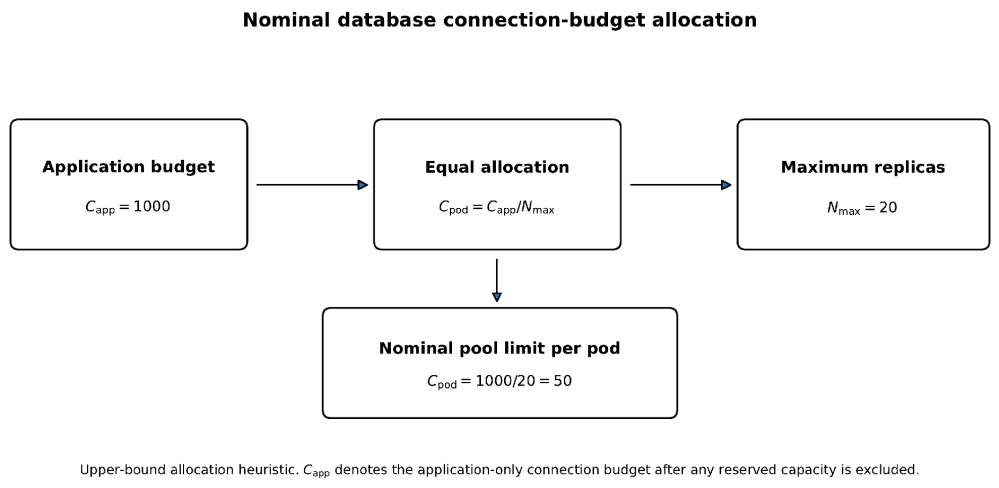

**Fig. 4. Nominal database connection-budget allocation across application replicas. Given an application connection budget $C_{app} = 1000$ and a maximum of $N_{max} = 20$ replicas, the upper-bound allocation is $C_{pod} = 50$ connections per pod. The allocation represents an initial configuration heuristic rather than measured connection utilization.**

## 4.2 Round-Robin versus Least Connections

The initial routing configuration used Round-Robin, which is the default load-balancing algorithm in Kong. Round-Robin distributes successive requests across backends without accounting for the number or duration of requests already in progress. If request durations vary, equal request counts can produce unequal backend occupancy.

During stress testing, some replicas exhausted their local database pools while other replicas retained idle connections. Aggregate database capacity therefore concealed localized starvation. Rather than immediately introducing a separate database-proxy layer, the ingress load-balancing policy was changed to Least Connections.

Kong documents both Round-Robin and Least Connections upstream algorithms. In Least Connections mode, active in-flight work contributes to backend selection [17]. After the change, project stress tests showed a more even distribution of occupied database connections and fewer localized pool shortages.

This observation is directionally consistent with Harjanti, Setiyani, and Trianto, who reported lower response time for Least Connections than Round-Robin at the higher connection rates in their experiment, while Round-Robin was marginally better at lower rates [29]. The present work does not claim that Least Connections is universally superior. The project did not preserve a complete, statistically controlled A/B dataset, so the contribution is an operational observation in one production-oriented environment.

## 4.3 Load-test method

Performance testing was performed with Grafana k6 in early 2023, prior to the writing of this article. k6 models load using virtual users (VUs) and reports HTTP request metrics such as request count, duration, and failure rate [30], [31]. The reported figures therefore describe the deployment’s configuration and behavior at that time rather than its current state.

The recorded evaluation parameters are summarized in Table 1. The tests used 2,000 concurrent VUs, with individual runs lasting approximately three to five minutes. Project testing indicated that runs longer than approximately three minutes did not materially alter the aggregate results being observed, so this interval was treated as sufficient for the reported steady-state comparison. The original granular time-series data were not preserved in a form suitable for reconstruction in this article; accordingly, the results are presented as aggregate project measurements rather than as a new controlled benchmark dataset.

*TABLE 1. Reported performance-test configuration and aggregate results.*

| | |
|---|---|
| **Test date** | Early 2023 |
| **Load generator** | Grafana k6 |
| **Concurrent VUs** | 2,000 |
| **Observed throughput** | approximately 2,000 HTTP requests/s |
| **Reported response-time metric** | below 100 ms |
| **Reported request error rate** | below 1% |
| **Effective test interval** | approximately 3 to 5 minutes; longer runs did not materially change the observed aggregate result |
| **Autoscaling** | Kubernetes Horizontal Pod Autoscaler |
| **Scaling inputs** | CPU and memory utilization |
| **Maximum evaluated replicas** | 20 application pods |
| **Ingress** | Kong Ingress Controller 2.8 (**end-of-support** since December 2023 [32]; still operating reliably in production, but not yet upgraded because the current operators lack the expertise to perform the upgrade) |
| **Database** | PostgreSQL |

## 4.4 Evaluation results

In the evaluated environment and request mix, the deployment sustained approximately 2,000 HTTP requests per second with 2,000 k6 VUs. The reported response-time metric remained below 100 ms and the request error rate remained below 1%. HPA adjusted the number of application replicas according to CPU and memory utilization and allowed the evaluated application tier to scale to a maximum of 20 pods.

Figure 5 presents these reported aggregate metrics. It is intentionally a summary figure rather than a time-series chart because the original temporal measurements were not available for reconstruction.

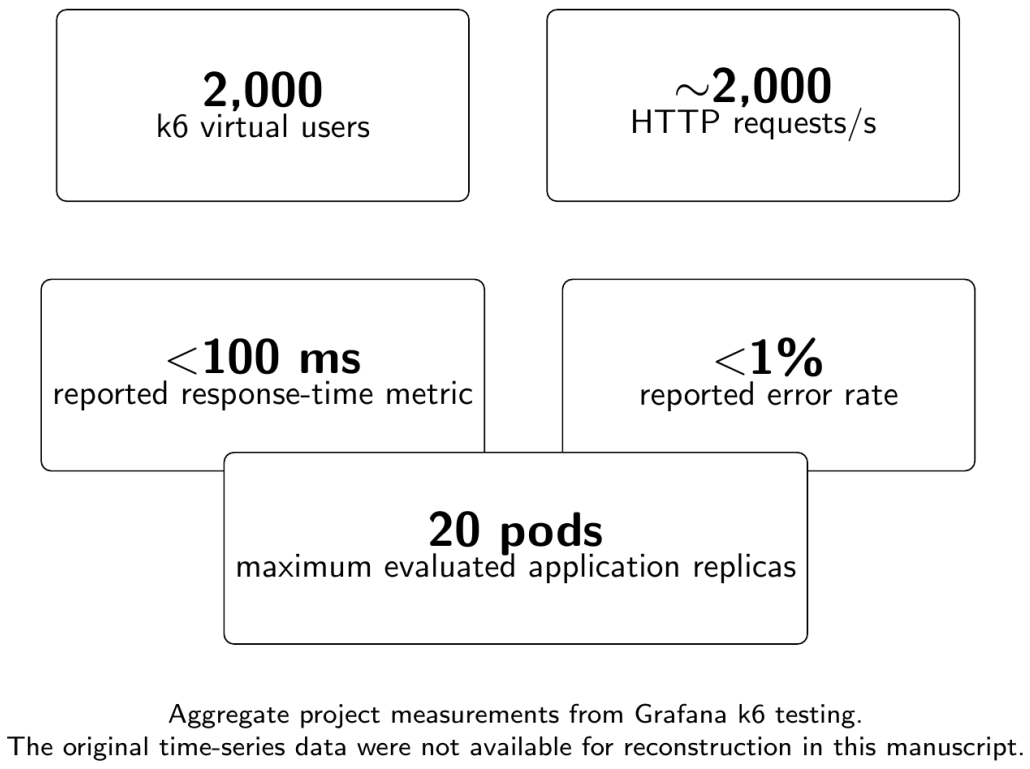

**Fig. 5. Aggregate project measurements from the Grafana k6 evaluation. The figure reports the values available from the project record and does not imply a reconstructed time series.**

The evaluation should be interpreted conservatively. The statement “approximately

2,000 requests/s” describes the tested deployment and workload, not an absolute capacity guarantee for every endpoint or enrollment scenario. The exact endpoint mix is especially important because cached course-search reads, authentication callbacks, registration writes, and legacy-dependent operations have different service-time and database characteristics.

## 4.5 Interaction among autoscaling, admission control, and database capacity

The evaluation illustrates why autoscaling cannot be considered independently from downstream constraints. Increasing the number of application pods expands CPU and memory capacity, but it also increases the number of independent database pools and may increase traffic to legacy services.

Three controls therefore operated together. First, HPA adjusted application replica count according to CPU and memory utilization. Second, infrastructure-level admission and priority policy reduced or prioritized traffic before it consumed application resources. Third, Least Connections distributed admitted traffic using active backend occupancy rather than simple request rotation.

The connection-pool model constrained the nominal per-pod database budget, while the admission-control layer limited the quantity and priority of work reaching those pools. The architecture therefore treated capacity as a cross-layer problem rather than relying on autoscaling alone.

## 4.6 Frontend findings

Lazy loading reduced initial frontend payload, and the custom LRU cache reduced repeated rendering for selected paths. Nevertheless, stress testing indicated that local optimization could not compensate for an imbalanced gateway. If one pod received disproportionate active work, cached capacity elsewhere did not prevent localized saturation.

This observation suggests a practical ordering for optimization: first ensure that requests are admitted and distributed appropriately; then optimize per-instance rendering and cache behavior. Otherwise, local improvements can be masked by system-level imbalance.

# 5 Operational Experience and Discussion

## 5.1 Long-term operation and maintenance

The initial architecture and migration were completed in approximately one month, with a substantial portion of effort devoted to environment setup and configuration tuning rather than application features. The more meaningful outcome was continued operation beyond the original student project. The public service remains available, and the changelog documents continuing releases through April 2026 [1], [2].

Student-led development also introduces continuity risk. Contributors graduate, credentials and operational knowledge must be transferred, and institutional responsibility must persist beyond the original team. Documentation, reproducible deployment procedures, ownership of secrets, access review, and collaboration with administrative and network-center engineers were therefore as important as the software stack.

## 5.2 Engineering lessons

### 5.2.1 Institutional constraints shape architecture

Self-hosting transferred responsibility from cloud providers to the project. Kubernetes operations, network addressing, external load balancing, database capacity, health checks, backup, updates, and monitoring became local concerns. Architecture was therefore shaped as much by organizational policy as by application requirements.

### 5.2.2 Policy should be enforced before expensive work

Moving privilege-based traffic admission to the infrastructure layer prevented lower-priority or ineligible traffic from consuming application and database capacity before classification. This was particularly valuable in a fixed-capacity, self-hosted environment.

### 5.2.3 Network location is not sufficient identity

IP allowlisting reduced exposure but did not establish who or what initiated a request. Internal request identity and RBAC provided an additional authorization context and reduced the assumption that requests from inside an institutional range are inherently trustworthy.

### 5.2.4 Dependency health differs from container health

A connector may be running while its legacy dependency is unavailable or slow. Dependency-aware health monitoring and response-time indication therefore provided information that container liveness alone could not provide.

### 5.2.5 Aggregate capacity can conceal local starvation

A database may have unused total capacity while a particular application replica exhausts its local pool. Pool allocation, request duration, load balancing, and autoscaling therefore need to be evaluated together.

### 5.2.6 More infrastructure functionality is not always better

Istio offered richer service-mesh functionality, but the resource cost observed during project testing was not justified by the required feature set. Kong supplied the needed ingress and traffic-management behavior with lower operational complexity for this deployment.

### 5.2.7 Mediated APIs are preferable to direct legacy database access

Direct table access would have produced short-term integration speed at the cost of validation, authorization, and maintainability. The PHP compatibility API preserved legacy business behavior while providing a controlled migration boundary.

## 5.3 Threats to validity and limitations

The findings should be interpreted with several limitations.

**Measurement validity.** The authors cannot provide a complete research dataset containing all raw k6 time series, exact percentile latency, resource histories, and repeated trials.

**Environmental validity.** The architecture was evaluated in one institutional data center, on one virtualization and network configuration, and against one legacy platform. The results therefore do not automatically generalize to other universities or public-cloud environments.

**Temporal validity.** The reported load test was conducted in early 2023. Component versions, traffic patterns, and the legacy system’s own behavior may have changed since then, and the figures reported here should be read as a record of that deployment at that time rather than as a current-state benchmark.

### 5.4 Future work

Future work will focus on improving the operational resilience, maintainability, and observability of the platform while preserving institutional security and confidentiality requirements. Potential improvements include further refinement of load-balancing and autoscaling strategies, enhanced service-health monitoring, continued performance characterization, and strengthened operational procedures for long-term system maintenance.

Because the platform remains an active institutional service, detailed infrastructure configurations, security policies, traffic-control rules, authentication mechanisms, and internal performance-test scenarios are not disclosed. Future evaluations will therefore emphasize aggregate and non-sensitive measurements that permit meaningful analysis without exposing information that could affect the security or operation of the production environment.

## 6 Conclusion

Modernizing the NTU course platform required substantially more than replacing a user interface. The project combined self-hosted virtualization, Kubernetes orchestration, Kong-based ingress control, PostgreSQL connection management, Elasticsearch-based course discovery with Redis caching, a server-side rendered Next.js frontend, institutional single sign-on (SSO), and a mediated interface to a session-oriented legacy application.

The **central technical contribution** of the project was a **policy-driven integration architecture** designed to modernize access to the existing course system without requiring an immediate replacement of the legacy application. Infrastructure-level traffic admission protected application capacity during periods of high demand. Internal request identity, request-characteristic validation, and role-based access control (RBAC) reduced dependence on network location as the primary trust signal. A transition token reduced exposure of the final application credential during the institutional authentication callback flow.

The architecture also improved **operational visibility**. Dependency-aware health monitoring and response-time indicators measured the condition of the actual service path rather than merely reporting whether individual containers were running. Request correlation enabled transactions to be traced across distributed components, significantly improving troubleshooting when failures occurred between the frontend, authentication layer, middleware, database infrastructure, and legacy application.

Performance testing conducted with Grafana k6 used **2,000 VUs**. In the evaluated environment, the platform sustained approximately **2,000 requests per second**, while keeping the reported **response-time metric below 100 ms** and the **error rate below 1%**. Kubernetes Horizontal Pod Autoscaling allowed the application tier to scale to as many as **20 replicas**.

The project further demonstrated that **equal allocation of database connections does not necessarily produce equal utilization**. Under a Round-Robin distribution strategy, requests could be assigned evenly while the duration of individual transactions caused active work to accumulate disproportionately on particular connection pools. This resulted in localized pool exhaustion despite apparently balanced request distribution. Replacing Round-Robin with a **Least Connections** strategy reduced the observed concentration of active work and improved utilization across the available pools.

Taken together, these results show that **successful legacy modernization depends on the interaction of application architecture, infrastructure policy, authentication, authorization, observability, and workload distribution**. Kubernetes provided a scalable execution environment, but **Kubernetes alone did not constitute the modernization**. The policy and integration layers were what allowed the new platform to operate safely within the constraints of a production university information system.

Beyond the technical architecture, delivering this modernization also required ongoing coordination with administrative and network-center stakeholders and sustained institutional support to keep the project moving from a student prototype to a production service; this experience report does not attempt to characterize that organizational dimension systematically, and a more thorough treatment of it is left to future work.

The NTU course-platform modernization therefore offers a central conclusion: **legacy systems can be modernized incrementally** through carefully designed policy, integration, security, observability, and workload-management layers, rather than through an immediate full-system replacement.

## Acknowledgments

This work is based on the modernization of the National Taiwan University course platform, which was developed primarily by a student-led team with technical assistance from university and external engineers.

The authors express sincere gratitude to Professor Hsin-Mu Tsai of the Department of Computer Science and Information Engineering at National Taiwan University for guidance, technical advice, and recommendations concerning load-balancing strategy.

The authors also thank Po-Hao (James) Chang for initiating the NTUCourse Neo project and providing the opportunity to participate in its transition from a student project to an institutional service.

As Lead Solution Architect for the production deployment, Y.-H. Chou was responsible for the overall architecture, infrastructure design, Kubernetes deployment, database architecture, integration strategy, gateway policy, and selected security and observability mechanisms described in this article. J.-P. Chu served as Lead Backend Engineer, leading development of the platform’s backend services. The authors also thank the NTU students who participated in testing and provided operational feedback.

## Data Availability Statement

The aggregate performance results supporting the findings of this study are reported in the article. Raw load-testing data, test scenarios, infrastructure configurations, security policies, internal API definitions, and operational logs are not publicly available because they contain security-sensitive information associated with an actively operated university information system.